\documentclass[
 reprint,
 amsmath,amssymb,
 aps, prb, longbibliography,
 raggedbottom,
]{revtex4-2}
\usepackage{graphicx}% Include figure files
\usepackage{dcolumn}% Align table columns on decimal point
\usepackage{booktabs}% Professional table rules
\usepackage{bm}% bold math

\usepackage[hidelinks]{hyperref}
\makeatletter
\def\toclevel@subsubsection{2}
\makeatother
\usepackage{comment}
\usepackage{xcolor}
\usepackage[caption=false]{subfig}

\begin{document}

\title{Quantifying numerical uncertainty in lattice thermal conductivity predictions}

\author{Xingyu Zhao}
\affiliation{Department of Applied Physics, School of Physics and Electronics, Hunan University, Changsha, 410082, China}

\author{Zeyu Liu}
\email{liuzyspe@hnu.edu.cn}
\affiliation{Department of Applied Physics, School of Physics and Electronics, Hunan University, Changsha, 410082, China}

%\date{July 11, 2026}

\begin{abstract}
Reliable first-principles predictions of lattice thermal conductivity require quantifying numerical uncertainty, yet a single reported value hides sensitivity to computational settings.
Harmonic, anharmonic, and transport parameters can jointly affect predictions, but the cost of first-principles calculations makes multiparameter scans impractical.
Convergence tests therefore vary one parameter at a time, leaving joint and separate contributions unquantified.
We introduce a multivariate numerical uncertainty quantification framework coupling density functional perturbation theory, a fine-tuned machine-learning interatomic potential, and a single phonon Boltzmann transport equation solver.
Using stratified sampling and Gaussian-process surrogates over a constrained feasible domain, we propagate joint parameter variations into full 300~K thermal conductivity distributions for silicon (Si), wurtzite gallium nitride (GaN), and metallic $\theta$-phase tantalum nitride ($\theta$-TaN).
Numerical settings alone yield coefficients of variation of $7.1\%$, $14.8\%$, and $20.2\%$, respectively, with a pronounced high-conductivity tail in GaN.
Conditional variance indicators separate main and pairwise effects, identifying the third-order cutoff as a common major source alongside material-specific transport mesh, broadening, and linear-response sensitivities.
Mapping joint samples to common transport settings lowers the standard deviation by about $24\%$ for Si and $22\%$ for $\theta$-TaN while leaving GaN nearly unchanged, isolating force-constant uncertainty from transport integration.
Together with quantified surrogate and cross-stage correction errors, the framework turns convergence testing into an uncertainty budget that guides pure-DFT calculations.
\end{abstract}

\maketitle

\section{\label{sec:intro}Introduction}

Lattice thermal conductivity ($\kappa$) is a key thermophysical property~\cite{cahill2014nanoscale,qian2021phonon}: thermoelectric conversion requires suppressed lattice heat transport~\cite{snyder2008complex}, whereas cooling of electronic devices requires efficient heat dissipation~\cite{garimella2012thermal,moore2014emerging}.
Accurate predictions of $\kappa$ are therefore essential for reliable thermal design.
Ab initio calculations combining density functional theory (DFT) with the phonon Boltzmann transport equation (BTE) predict $\kappa$ without empirical fitting parameters and are now routine for crystalline materials~\cite{McGaughey2019,esfarjani2011heat,lindsay2012thermal,lindsay2013first,lindsay2013abinitio}.
As these predictions increasingly guide materials screening and device design, a single reported value provides no indication of whether it is reliable to within a few percent or uncertain by tens of percent.
Uncertainty quantification (UQ) is well established in computational science and engineering, where predictions are reported as distributions and the inputs that dominate their spread are ranked~\cite{roy2011comprehensive}.
Systematic UQ in thermal transport has emerged only more recently~\cite{parks2020uncertainty,srivastava2025computational}.
The uncertainty of first-principles thermal conductivity predictions arises from two distinct sources: model uncertainty from physical descriptions and approximations, and numerical uncertainty from discretization and numerical solution.

Previous uncertainty studies have focused primarily on model uncertainty, particularly exchange-correlation (XC) functionals, and on comparisons across simulation codes or potentials~\cite{jain2015effect,parks2020uncertainty,srivastava2025computational}.
For 50 semiconductors, Srivastava et al. reported mean absolute percentage differences exceeding 20\% between conductivities obtained with different XC functionals, whereas different BTE solvers agreed within about 1\% for identical force constants and zero-shot machine-learning potentials exhibited much larger errors~\cite{srivastava2025computational}.
Other work has examined model extensions such as higher-order anharmonicity, nuclear quantum effects, defects, and disorder~\cite{feng2016quantum,tian2018unusual,shulumba2017lattice,garg2011role,feng2015spectral}.
Even with a fixed physical model, numerical settings still introduce substantial uncertainty through the accuracy of the force constants~\cite{xie2017effect,srivastava2025computational}. Prior work has further shown that fourth-order force constants are far more sensitive to the roughness of the potential energy surface and the displacement step size than second- and third-order constants~\cite{zhou2023extreme}.
Density functional perturbation theory (DFPT) provides harmonic force constants together with response quantities such as Born effective charges and dielectric tensors.
Their accuracy depends on both DFT and DFPT numerical parameters~\cite{giannozzi1991abinitio,baroni2001phonons,giannozzi2009quantum,petretto2018convergence,Janssen2024}.
Anharmonic force constants are commonly extracted using finite displacements and finite differences, which depend on supercell size, interaction cutoff, and displacement amplitude~\cite{esfarjani2008method,esfarjani2011heat}.
The transport step adds its own numerical uncertainty because scattering rates are integrated on a finite wavevector mesh and the energy-conserving delta function of three-phonon scattering is replaced by a broadened profile, such as an adaptive Gaussian function~\cite{li2014shengbte}.

Existing convergence tests typically vary only one parameter at a time or a small subset while keeping the remaining settings at values adopted from earlier work~\cite{lindsay2013abinitio,lindsay2012thermal,esfarjani2011heat,wu2016zno,kundu2021tan}.
In a benchmark of three open-source packages, expert calculations of four materials under prescribed XC functionals and pseudopotentials still fell within at most $\pm 15\%$ of their mean, with the spread arising from cubic rather than harmonic force constants~\cite{McGaughey2025}.
Because that benchmark compares implementations and group-specific workflows rather than systematically scanning numerical parameters within a single solver, both the joint effect of force-constant and transport settings on a given material and their respective contributions remain unquantified.
The bottleneck is the anharmonic force-constant calculation, where each displaced supercell configuration requires a separate DFT evaluation and a single dataset can contain hundreds or even thousands of configurations~\cite{esfarjani2008method,li2014shengbte}.
Because changing the supercell or displacement amplitude requires a full rerun and extending the cutoff adds further shells, a systematic multiparameter scan is impractical with DFT alone.

Machine-learning interatomic potentials (MLIPs), including modern equivariant neural-network architectures trained on first-principles data, reproduce DFT energies and forces at a small fraction of the cost~\cite{batzner2022e3,musaelian2023learning,batatia2022mace}.
In a finite-displacement calculation, an MLIP leaves the number of displaced configurations unchanged but replaces each DFT force evaluation with a cheaper network prediction~\cite{jacobs2025practical}.
Pretrained universal potentials avoid training from scratch and capture phonon dispersions qualitatively~\cite{Batatia2024,loew2025universal,anam2025assessment}, but without fine-tuning their quantitative $\kappa$ errors remain large~\cite{srivastava2025computational,anam2025assessment}.
This limitation arises largely because third-order force constants involve higher-order derivatives and amplify small inaccuracies in the forces.
Fine-tuning a foundation model on a small set of DFT configurations for the target material restores near-DFT accuracy in forces and harmonic phonons~\cite{grandel2026targeted,hanseroth2025finetuning,tompa2026finetuning} and improves anharmonic $\kappa$ predictions~\cite{grandel2026targeted}.

Here, we develop a hybrid DFPT-MLIP-BTE workflow for multivariate uncertainty quantification of lattice thermal conductivity.
Instead of comparing different codes or varying one setting at a time, we sample harmonic, anharmonic, and transport parameters together over a feasible domain.
DFPT provides the harmonic force constants along with the dielectric tensor and Born effective charges for polar materials, letting us test linear-response convergence settings directly.
Anharmonic force constants are obtained from finite differences using MACE, pretrained on the Open Materials 2024 (OMat24) dataset and fine-tuned on DFT data for each material~\cite{batatia2022mace,Batatia2024,barros2026omat24}.
We apply the workflow to three crystals with distinct bonding: Si, wurtzite GaN, and metallic $\theta$-TaN.
After validating the fine-tuned potentials and transport response, we use constrained stratified sampling and Gaussian-process surrogates to obtain full distributions of thermal conductivity.
Conditional-variance indicators over the constrained domain quantify the spread associated with individual parameters and nonadditive pairwise couplings.
Mapping all joint samples to common mesh and broadening settings separates force-constant uncertainty from transport integration.
We also estimate surrogate reconstruction errors and correction errors, including scheme dependence and cross-stage interactions.
Together with computational cost estimates, these results provide an uncertainty budget and guide convergence choices for pure-DFT calculations.
The decoupled force-constant modules further allow the workflow to be applied to other materials and extended to additional scattering channels such as four-phonon or electron-phonon coupling.

\section{\label{sec:method}Methods}

\subsection{\label{sec:material}Test materials}
We select three crystals spanning distinct bonding types, symmetries, and numerical sensitivities within a single parameter space and analysis workflow: nonpolar covalent Si ($Fd\bar{3}m$), polar semiconducting wurtzite GaN ($P6_3mc$), and metallic hexagonal $\theta$-TaN ($P\bar{6}m2$).
Throughout the uncertainty quantification analysis, we use the in-plane lattice thermal conductivity $\kappa_{xx}$ as the target observable ($\kappa_{xx}=\kappa_{zz}$ for cubic Si), while monitoring the out-of-plane component $\kappa_{zz}$ in stability checks for GaN and $\theta$-TaN.

Si serves as the nonpolar reference system without polar corrections, and its calculated conductivity has a well-documented dependence on the exchange-correlation functional~\cite{jain2015effect,parks2020uncertainty}.
Wurtzite GaN is strongly polar and requires a nonanalytical correction (NAC) built from the Born effective charges and the high-frequency dielectric tensor from DFPT~\cite{lindsay2012thermal,dagli2019thermal,wu2016zno}.
Its phonon dispersion is therefore particularly sensitive to the DFPT convergence parameter tr2\_ph (Sec.~\ref{sec:sample-space-results}). Besides, GaN also requires testing the acoustic sum rule on Born charges (zasr).
In metallic $\theta$-TaN, a wide acoustic-optical phonon gap suppresses three-phonon scattering and leads to predictions of ultrahigh lattice thermal conductivity~\cite{Guo2018,kundu2021tan}, consistent with recent single-crystal measurements of high total thermal conductivity~\cite{liu2026high,Li2026}.
Because the intrinsic scattering rates are small, modest absolute variations in the rates produce large relative changes in phonon lifetimes and $\kappa$.
Note that experimental reports on $\theta$-TaN measure total thermal conductivity including electronic heat conduction and electron-phonon scattering, whereas our workflow computes pure lattice thermal conductivity without electron-phonon coupling.

\begin{figure*}[t]
  \centering
  \includegraphics[width=0.98\textwidth]{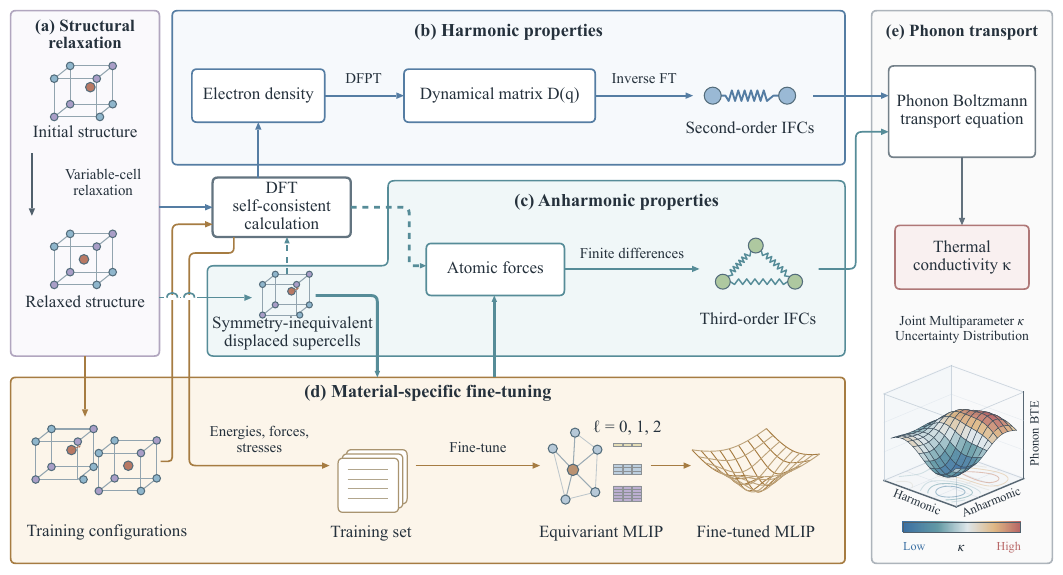}
  \caption{Hybrid DFPT-MLIP-BTE workflow. The second-order (FC2) and third-order (FC3) force constants are constructed separately and reused for identical settings. BTE calculations are performed for each joint sample.}
  \label{fig:workflow}
\end{figure*}

\subsection{\label{sec:mlip}MLIP fine-tuning}
We fine-tune the pretrained equivariant message-passing potential mace-omat-0-medium.model~\cite{batatia2022mace,Batatia2024} (MACE, pretrained on OMat24~\cite{barros2026omat24}).
Both OMat24 and our Quantum ESPRESSO~\cite{giannozzi2009quantum} labels rely on the Perdew--Burke--Ernzerhof (PBE) functional~\cite{perdew1996generalized} and the projector-augmented-wave (PAW) formalism.

Variable-cell structural relaxations are performed in Quantum ESPRESSO before labeling.
All DFT calculations use PAW pseudopotentials and kinetic-energy cutoffs of ecutwfc$\,=\,$60 and ecutrho$\,=\,$480~Ry for Si, and 80 and 640~Ry for GaN and $\theta$-TaN.
Metallic $\theta$-TaN is treated with finite electronic smearing.
Before labeling, the planewave cutoff and primitive-cell $k$ mesh are converged to better than $1$~meV/atom. The resulting primitive-cell $k$ meshes are $10\times10\times10$ for Si, $6\times6\times6$ for GaN, and $10\times10\times10$ for $\theta$-TaN.
Each supercell repeats the primitive cell by half the converged $k$-mesh dimension along each direction, which directly yields integer supercells of $5\times5\times5$, $3\times3\times3$, and $5\times5\times5$ for Si, GaN, and $\theta$-TaN, respectively.
A $2\times2\times2$ Monkhorst--Pack $k$ mesh on the supercell maintains a consistent reciprocal-space density.
The training set contains five supercell configurations per material: three with small random atomic displacements ($\sigma=0.01$--$0.03$~\AA{}) and two combining $\pm1\%$ isotropic strain with $\sigma=0.03$~\AA{} displacements (anisotropic and shear strains are omitted because third-order force constants are evaluated at equilibrium lattice constants).
The validation set consists of three displaced supercells ($\sigma=0.01$--$0.03$~\AA{}) in which only two atoms are displaced. Absolute force RMSEs are reported together with coefficients of determination for the third-order force constants ($R^2_{\Phi^{(3)}}$) in Sec.~\ref{sec:results}.

Fine-tuning retains the pretrained architecture: $2$ message-passing layers, $128$ channels, correlation order $3$, $l\le3$, and a $6$~\AA{} cutoff. A single \texttt{Default} head is used, with isolated-atom energies fixed to DFT values. The loss combines total energies, atomic forces, and stresses with weights $10:100:5$. We use \texttt{AMSGrad}, a batch size of $1$, and an initial learning rate of $5\times10^{-5}$ that decays according to the validation loss. Training runs for $2000$ epochs, without early stopping, on one NVIDIA GeForce RTX~4090 GPU. Comparable protocols have been used to fine-tune MLIPs from a few labeled configurations~\cite{tompa2026finetuning,hanseroth2025finetuning,zhang2026minimum}.

\subsection{\label{sec:hybrid}Hybrid force-constant workflow}
Figure~\ref{fig:workflow} summarizes the hybrid route.
Second-order interatomic force constants (FC2) are computed using DFPT.
The \texttt{ph.x} calculation runs on a uniform phonon wavevector mesh $n_{q1}\times n_{q2}\times n_{q3}$ (nq), where tr2\_ph sets the convergence criterion for the self-consistent Sternheimer linear-response equations.
Real-space FC2s are obtained by an inverse Fourier transform in q2r.x with Wigner--Seitz cell weight folding.
In q2r.x, zasr specifies the acoustic sum rule applied solely to the Born effective charges entering the nonanalytical term of polar materials. Translational acoustic sum rules for the interatomic force constants themselves are handled separately via the asr setting in phonon post-processing.

Third-order force constants (FC3) are evaluated using \texttt{thirdorder}~\cite{esfarjani2008method,li2014shengbte} on displaced supercells whose atomic forces are predicted by the fine-tuned MACE model.
Using a four-point central finite difference for two displaced degrees of freedom $(j,\beta)$ and $(k,\gamma)$ with a common amplitude $\vert\Delta u_{j\beta}\vert = \vert\Delta u_{k\gamma}\vert = \Delta u$,
\begin{equation}
\Phi^{(3)}_{i\alpha,j\beta,k\gamma}\simeq
-\frac{F^{++}_{i\alpha}-F^{+-}_{i\alpha}-F^{-+}_{i\alpha}+F^{--}_{i\alpha}}
{4\Delta u_{j\beta}\Delta u_{k\gamma}},
\label{eq:fc3}
\end{equation}
where $F^{\pm\pm}_{i\alpha}$ is the force on atom $i$ along $\alpha$ in the configuration in which the two displaced degrees of freedom $(j,\beta)$ and $(k,\gamma)$ carry the signs of the superscripts.
This scheme carries truncation error of $O(\Delta u^2)$ and force-noise amplification $O(\epsilon_F/\Delta u^2)$.
To prevent periodic-image interactions, the interaction cutoff radius $r_{\mathrm c}$ (defined in \texttt{thirdorder} as the midpoint distance between the $N$th and $(N+1)$th neighbor shells) is constrained by $r_{\mathrm c} \le 0.45 L_{\min}$, where $L_{\min}=\min_{\mathbf{R}\in\Lambda_{\text{sc}}\setminus\{0\}}\vert\mathbf{R}\vert$ is the shortest nonzero supercell lattice vector.

Lattice thermal conductivity is obtained at 300~K by solving the iterative linearized phonon BTE in ShengBTE~\cite{li2014shengbte} with three-phonon and natural-abundance isotope scattering:
\begin{equation}
\kappa_{\alpha\beta} = \frac{1}{VN_{\mathbf q}} \sum_{\lambda} C_{\lambda} v_{\lambda,\alpha} F_{\lambda,\beta},
\label{eq:bte}
\end{equation}
where $V$ is the primitive-cell volume, $N_{\mathbf q}$ is the number of grid points (ngrid), $C_\lambda$ is the mode heat capacity, $v_{\lambda,\alpha}$ is the group velocity, and $F_{\lambda,\beta}$ is the effective vector mean free path including the iterative nonequilibrium correction.
Energy conservation in the three-phonon scattering rates is approximated by an adaptive Gaussian whose width (scaled by group-velocity differences and $\Delta\mathbf{q}$) is controlled by the dimensionless factor scalebroad.
The nonanalytical switch is enabled only for GaN.

\subsection{\label{sec:param}Sampling space}
Numerical parameters are grouped by computational stage: tr2\_ph, nq, and zasr (FC2); supercell, cutoff, and displacement (FC3); and ngrid and scalebroad (BTE).
Univariate scans first map how $\kappa$ and cost depend on each factor while holding all other parameters fixed at the material-specific baseline configurations.
Joint sampling then selects discrete levels within the commonly used region to quantify output distributions under simultaneous variation.

Following typical supercell lengths of roughly 20~\AA{} (FC2) and 15~\AA{} (FC3)~\cite{srivastava2025computational}, univariate scans cover 0.5--1.5 times these lengths and joint sampling covers 0.75--1.25 times, converted to integer multiples $n$ along the shortest primitive-cell lattice vector (lower bounds rounded up, upper bounds rounded down).
Using a single integer $n$ preserves a uniform protocol across all three materials, although for wurtzite GaN ($c/a\approx 1.63$) it oversamples the $c$ direction relative to an anisotropic mesh.

In the univariate scans, tr2\_ph is tightened from $10^{-12}$ in decade steps until adjacent $\kappa_{xx}$ values differ by less than $2\%$. Joint sampling retains four consecutive levels, $10^{-12}$--$10^{-15}$ for Si and $\theta$-TaN and $10^{-13}$--$10^{-16}$ for GaN, whose coarsest level is excluded as numerically unresolved.
For the third-order cutoff, the univariate scans start from the second neighbor shell and are capped at a midpoint radius of 5.8~\AA{}, leaving a 0.2~\AA{} margin inside the 6~\AA{} MACE radial cutoff to avoid poorly constrained higher-order force derivatives near the decaying radial envelope (SM Sec.~X). Joint sampling then retains the shells within this cap, spanning the literature-reported interaction ranges (second shell in Si and GaN; third shell in $\theta$-TaN).
Displacement amplitudes are 0.01, 0.02, and 0.03~\AA{}.
The factor zasr is varied only for polar GaN (fixed as a nominal placeholder when NAC is disabled).

For BTE transport, ngrid takes 12, 16, 20, 24, and 28 points per direction, and scalebroad takes 0.1, 0.5, 1.0, 1.5, and 2.0.
The upper bound ngrid$\,=\,$28 balances transport cost against accuracy across the three cells without enforcing an identical reciprocal-space density.
Note that scalebroad levels are nearly equally spaced linearly (0.4, 0.5, 0.5, 0.5) but span a factor of 5 between 0.1 and 0.5, affecting the uniform index-based mapping to $[0,1]$ in Sec.~\ref{sec:uq}.

\subsection{\label{sec:sampling}Sampling strategy}
Because force constants constructed once at a given setting can be reused across all BTE evaluations, the workflow exploits a block-paired design that separates force-constant generation (FC2/FC3) from transport integration (BTE).

First, a $2^3$ full factorial design on one representative discretization or truncation factor per stage measures cross-stage coupling: nq (FC2), cutoff (FC3), and ngrid (BTE), coded as $x_i\in\{-1,+1\}$ with all other parameters fixed.
Because tr2\_ph and scalebroad are not included in this screen, potential cross-stage couplings involving them remain a limitation when interpreting factor-transfer checks in Sec.~\ref{sec:grid-correction}.
The factorial coefficients are computed by
\begin{equation}
b_S = \frac{1}{8}\sum_{m=1}^{8} \kappa_{xx}^{(m)} \prod_{i\in S} x_i^{(m)}, \qquad S\subseteq\{1,2,3\},
\label{eq:factorial}
\end{equation}
normalized by the mean $\bar{\kappa}_{xx}$, and expressed as percentages.
Because $b_{ij}$ represents a half-effect (full corner spread $2\vert b_{ij}\vert$ relative to an additive model), coefficients below $1\%$ and much smaller than the dominant main effects indicate weakly coupled stages.

Under weak cross-stage coupling (satisfied by Si, GaN, and $\theta$-TaN), the total sample count is chosen as an integer multiple (six for Si and GaN, eight for $\theta$-TaN) of the (ngrid, scalebroad) block size so every BTE pair appears equally often.
Force-constant factor combinations satisfying $r_{\mathrm c}\le 0.45 L_{\min}$ receive balanced quotas, with remainders allocated to keep factor marginals balanced.
After random block pairing, simulated annealing minimizes the sum of squared off-diagonal Pearson correlations of the input variables by swapping whole blocks between rows, preserving within-block combinations and quotas.
Residual input correlations of the resulting design are reported in Sec.~\ref{sec:sampling-results}.
Extensions for strongly coupled stages are not triggered in this work.

\subsection{\label{sec:uq}Uncertainty quantification}
Uncertainty is characterized by the mean, standard deviation $\sigma_\kappa$, coefficient of variation $\sigma_\kappa/\bar\kappa$, and quantile intervals of $\kappa_{xx}$.
Monotonic associations and conditional associations are measured via Spearman rank correlation $\rho_s$ and partial rank correlation coefficients (PRCC)~\cite{marino2008prcc}, with $95\%$ confidence intervals obtained from $500$ percentile bootstrap resamples of whole sample rows~\cite{efron1993bootstrap}.
Main-effect variance contributions from discrete levels are summarized by the one-way variance ratio
\begin{equation}
\eta_i^2=\frac{\sum_g n_g(\bar\kappa_g-\bar\kappa)^2}{\sum_{m=1}^{N}(\kappa_m-\bar\kappa)^2},
\label{eq:uq-eta2}
\end{equation}
where $n_g$ and $\bar\kappa_g$ are the sample count and mean conductivity at level $g$ of factor $i$, $\bar\kappa$ is the overall mean, and $N$ is the number of samples.

To evaluate global first-order ($S_i$) and pairwise ($S_{ij}$) sensitivities across the constrained sampling domain, we fit a Gaussian-process (GP) surrogate model to the joint samples.
Discrete ordinal factors are mapped uniformly by candidate index to $[0,1]$, and binary zasr is encoded as $0/1$ (one-hot when there are more than two levels).
The GP employs an automatic-relevance-determination (ARD) RBF kernel plus white noise, with hyperparameters optimized via maximum marginal likelihood using 15 random restarts.
Predictive accuracy is evaluated via 5-fold cross-validation ($Q^2$ and RMSE).
The first-order indicator $S_i$ is the surrogate counterpart of $\eta_i^2$, and the pairwise indicator $S_{ij}$ measures the nonadditive pair-associated response:
\begin{equation}
\begin{aligned}
S_i&=\frac{\operatorname{Var}_{\Omega}[\mathbb E_{\Omega}(f\mid x_i)]}{\operatorname{Var}_{\Omega}(f)},\\
S_{ij}&=\frac{\operatorname{Var}_{\Omega}[\mathbb E_{\Omega}(r\mid x_i,x_j)]}{\operatorname{Var}_{\Omega}(f)},
\end{aligned}
\label{eq:uq-conditional-variance}
\end{equation}
where $f$ is the surrogate prediction, $r$ is its residual after an additive fit, $\Omega$ is the constrained discrete domain giving equal weight to every feasible combination, and the conditional expectations are taken as the corresponding group means.
Because the supercell-cutoff constraint induces correlated inputs, these indices estimated on the constrained domain reflect both direct parameter influence and constraint-induced coupling.

Computational costs are summarized by the geometric mean of adjacent-level cost ratios.
FC2 and BTE costs use measured stage times, while FC3 costs are estimated from the number of displaced configurations multiplied by the DFT cost per configuration, assumed proportional to atom count at fixed electronic $k$ mesh.

\subsection{\label{sec:grid-correction}Mesh and broadening correction}
To separate BTE transport discretization effects (ngrid and scalebroad) from force-constant construction effects (FC2 and FC3), samples are corrected to common transport mesh and broadening settings.
With fixed baseline force constants, the transport mesh $n$ and broadening coefficient $s_b$ are scanned jointly. For reference settings $(n_{\mathrm{ref}}, s_{b,\mathrm{ref}})$, the correction factor and corrected conductivity are
\begin{equation}
\begin{aligned}
C(n,s_b)&=\frac{\kappa_0(n_{\mathrm{ref}},s_{b,\mathrm{ref}})}{\kappa_0(n,s_b)},\\
\kappa_{\mathrm{ref}}(\mathbf x)&=\kappa(\mathbf x)\,C(n,s_b),
\end{aligned}
\label{eq:correction}
\end{equation}
where the subscript 0 denotes the baseline force constants.
Applying Eq.~\eqref{eq:correction} across the joint ensemble collapses the BTE-induced spread to the reference level while preserving the force-constant variance. Transferability of the correction across distinct force-constant settings is evaluated in Sec.~\ref{sec:results} through the $2^3$ interaction checks and a direct residual variance comparison.

\section{\label{sec:results}Results and analysis}

\subsection{\label{sec:validation}\label{sec:Si}\label{sec:GaN}\label{sec:TaN}Fine-tuning and transport validation}
\begin{figure*}[t]
\centering
\includegraphics[width=\textwidth]{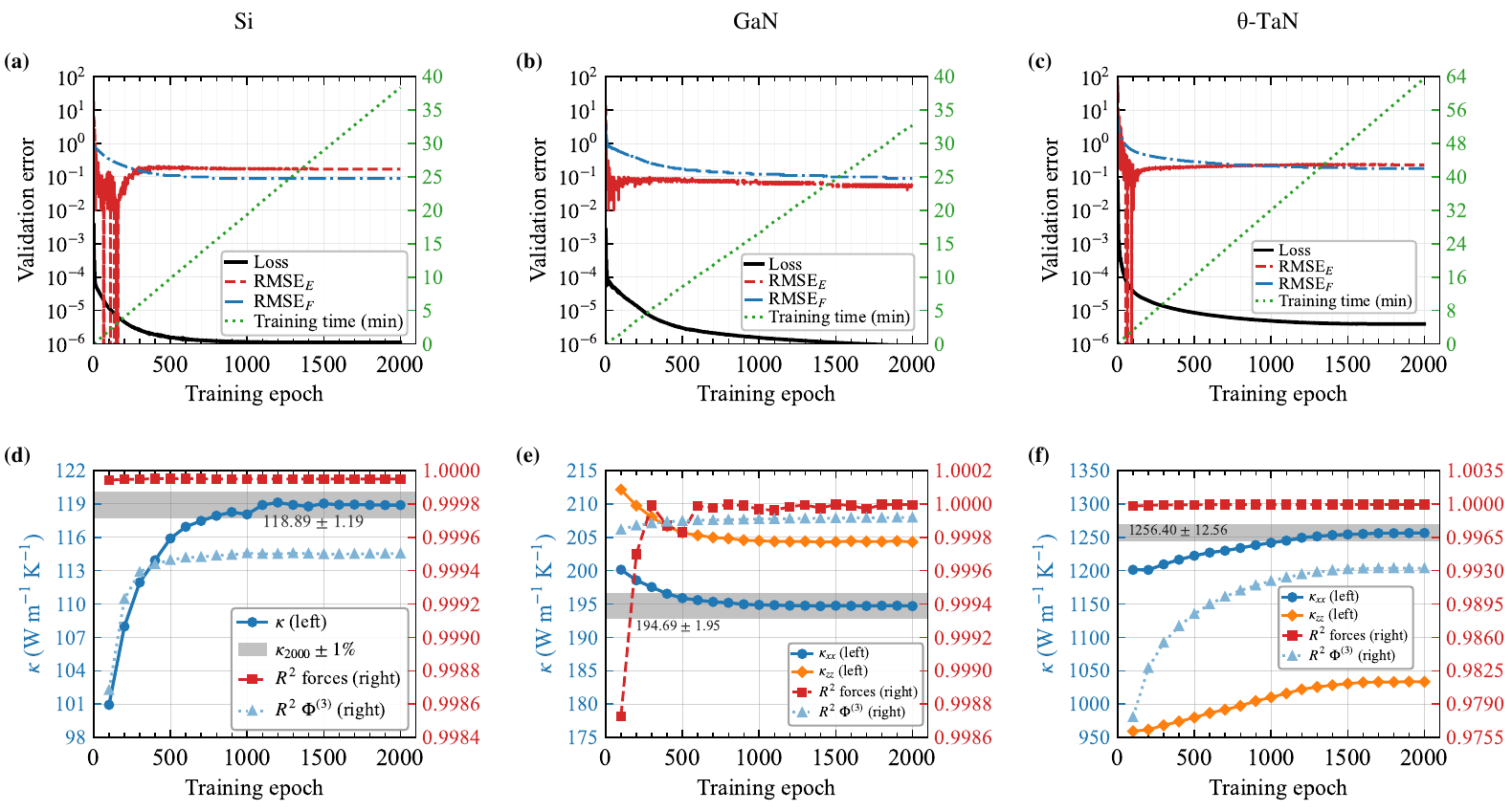}
\caption{Fine-tuning and transport validation.
Columns correspond to Si, GaN, and $\theta$-TaN.
(a--c) Validation loss, energy and force errors, and cumulative training time.
(d--f) Conductivity and coefficients of determination for forces and third-order force constants versus training epoch.
Gray bands mark $\pm1\%$ of the final in-plane conductivity. Out-of-plane components are also shown for GaN and $\theta$-TaN.}
\label{fig:mlip-validate}\label{fig:mlip-validate-gan}\label{fig:mlip-validate-tan}
\end{figure*}
Since anharmonic force constants rely on forces predicted by MACE, we first examine the accuracy of the fine-tuned potentials on the validation set (Sec.~\ref{sec:mlip}) and the stability of the resulting transport response.
Figures~\ref{fig:mlip-validate}(a--c) show the validation loss, energy and force errors, and cumulative training time over 2000 epochs.
Energy errors quickly reach a low, fluctuating level, whereas force errors keep decreasing before approaching a plateau.
At epoch 2000, the validation energy RMSEs are $0.17$, $0.05$, and $0.23$~meV/atom for Si, GaN, and $\theta$-TaN, respectively, and the force RMSEs are $0.09$, $0.09$, and $0.18$~meV/\AA{}. Total training times are $38.4$, $32.7$, and $63.6$~min.

Figure~\ref{fig:mlip-validate}(d--f) shows that the lattice thermal conductivity obtained from each training checkpoint also stabilizes during fine-tuning.
For Si, all checkpoints from epoch 800 onward lie within $\pm1\%$ of the epoch-2000 in-plane value. The corresponding onset epochs are 400 for GaN and 1100 for $\theta$-TaN, rising to 500 and 1300, respectively, when the out-of-plane component must satisfy the same criterion.
By epoch 2000, all three materials reach a stable conductivity plateau.
The in-plane conductivities are $118.9$, $194.7$, and $1256.4$~W/mK, differing from the pure-DFT values by $+6.6\%$, $-2.8\%$, and $+2.0\%$, respectively.
Mode-resolved three-phonon scattering rates agree overall with DFT, and the conductivity deviations vary only weakly between 300 and 900~K.

Although the coefficient of determination for forces approaches unity early in training, the conductivity continues to change.
To examine this difference, we quantify the agreement of the third-order force constants with DFT using
\begin{equation}
R^2_{\Phi^{(3)}}=1-
\frac{\sum_{\mu}\left(\widehat{\Phi}^{(3)}_{\mu}-\Phi^{(3),\mathrm{DFT}}_{\mu}\right)^2}
{\sum_{\mu}\left(\Phi^{(3),\mathrm{DFT}}_{\mu}-\overline{\Phi^{(3),\mathrm{DFT}}}\right)^2}.
\label{eq:fc3-r2}
\end{equation}
where $\mu$ runs over all compared atomic triplets and their $27$ Cartesian components, hats denote MACE predictions, and the overbar denotes the overall DFT mean.
Between the first checkpoint and epoch 2000, $R^2_{\Phi^{(3)}}$ increases from $0.9987$, $0.99985$, and $0.9776$ to $0.9995$, $0.99992$, and $0.9933$ for Si, GaN, and $\theta$-TaN, respectively.
Because anharmonic force constants are obtained from finite differences of forces with respect to two displacements, they are particularly sensitive to local force errors. These errors can affect three-phonon scattering even when overall force fitting is accurate.
Force accuracy alone thus does not establish a conductivity plateau.
These results show that the standard loss on energies, forces, and stresses is sufficient: no explicit force-constant term is needed, and the epoch-2000 potentials are used in all subsequent calculations.

Using these potentials, we further compare thermal transport from finite-difference force constants constructed with DFT and MACE forces.
With identical finite-difference and transport settings and the third-order force constants fixed at their DFT values, replacing DFT forces with MACE forces in constructing the finite-difference second-order force constants (FC2) changes the in-plane thermal conductivity by less than $2.5\%$ for all three materials.
Replacing the third-order force constants with MACE predictions as well preserves the same $<2.5\%$ agreement (SM Sec.~VIII).
These comparisons show that the accuracy of the fine-tuned forces is not restricted to the hybrid DFPT-MLIP route and provide the basis for the finite-difference extension discussed in Sec.~\ref{sec:discussion}.

\subsection{\label{sec:sample-space-results}\label{sec:sampling-results}Sampling space and design}
The length-scale rules in Sec.~\ref{sec:param} give nq ranges of $4^3$--$6^3$, $5^3$--$7^3$, and $6^3$--$8^3$ for Si, GaN, and $\theta$-TaN, respectively.
Corresponding supercell ranges are $3^3$--$4^3$, $4^3$--$5^3$, and $4^3$--$6^3$.
Common physical length scales thus yield material-specific meshes and supercells rather than identical repetition counts.

Univariate scans further identify the valid levels.
For GaN, tightening tr2\_ph from $10^{-12}$ to $10^{-13}$ lowers the in-plane conductivity from $1308.30$ to $176.15$~W/mK, a decrease of about $86.5\%$.
This excessive threshold dependence indicates an unreliable harmonic response at $10^{-12}$ (imaginary phonon modes), so that level is excluded and sampling uses $10^{-13}$--$10^{-16}$.
The cutoff ranges combine interaction lengths commonly used in the literature with the model-distance limit.
For Si, the second through fourth shells correspond to midpoint radii $r_{\mathrm c}=4.201$--$5.714$~\AA{}~\cite{esfarjani2011heat}.
The second through ninth shells are used for GaN~\cite{lindsay2012thermal,wu2016zno} and the third through ninth shells for $\theta$-TaN~\cite{kundu2021tan,Kundu2024}, with midpoint radii spanning $2.595$--$4.774$~\AA{} and $3.317$--$5.647$~\AA{}, respectively.
At scalebroad $=0.1$, the out-of-plane conductivity of $\theta$-TaN is unstable, so we retain $0.5$--$2.0$.
The \texttt{simple} and \texttt{crystal} options of zasr give the same Born-charge corrections for GaN and leave the harmonic force constants unchanged.
GaN sampling therefore keeps \texttt{no} and \texttt{crystal}, encoded as $0$ and $1$ in the surrogate.
The transport mesh is restricted to $12^3$--$28^3$ by computational cost. The associated finite-mesh bias is discussed in Sec.~\ref{sec:reference-correction}.
The final levels are listed in the Candidate values column of Table~\ref{tab:sampling-results}.

From the univariate scans, nq, cutoff, and ngrid represent the FC2, FC3, and BTE stages in a $2^3$ full factorial test, with the other parameters fixed.
Pairwise interactions stay below $1\%$, and the largest values ($0.94\%$, $0.69\%$, and $0.91\%$) come from the cutoff-transport mesh pair. Three-factor interactions stay below $0.04\%$.
These terms are small, so within-stage joint coverage and cross-stage balanced pairing are sufficient over the tested ranges.

For Si and GaN, each of the $25$ combinations of transport mesh and broadening is repeated $6$ times. For $\theta$-TaN, each of the $20$ combinations is repeated $8$ times, yielding $150$ samples for Si and GaN and $160$ for $\theta$-TaN.
Factor quotas are listed in the Samples/level column of Table~\ref{tab:sampling-results}.
These samples require only $12/15$, $24/48$, and $12/60$ distinct FC2/FC3 settings.
Identical force constants are reused across transport combinations, and matching results from the univariate scans are reused as well, further reducing the number of calculations.
After the cross-stage pairing optimization, the largest absolute input correlations excluding the constrained supercell-cutoff pair are $0.015$, $0.029$, and $0.013$, so the additional linear associations introduced by the design are weak and confounding in parameter-effect estimation is limited.

\begin{table*}[t]
\centering
\caption{Joint sampling levels, quotas, and sensitivity statistics.
Samples/level and Spearman/PRCC signs follow candidate-level order, which is the left-to-right order in Candidate values.
A positive coefficient for \texttt{tr2\_ph} therefore means that tightening the threshold increases $\kappa_{xx}$, while a positive coefficient for zasr means crystal gives higher $\kappa_{xx}$ than no.
Spearman, PRCC, and $\eta^2$ are estimated from joint samples, with zasr omitted where it is fixed. $S_i$ is a surrogate conditional-variance indicator over the feasible domain.
Material headings give distinct FC2/FC3 setting counts and maximum absolute normalized pairwise interaction coefficients.
Cost is the geometric mean of cost ratios between adjacent levels. $\dagger$ denotes estimated DFT costs for FC3.
For nonpolar Si and metallic $\theta$-TaN, the nonanalytical correction is disabled, so zasr=crystal (fixed) is a nominal placeholder and does not affect $\kappa$.}
\label{tab:sampling-results}
\footnotesize\setlength{\tabcolsep}{2.1pt}\renewcommand{\arraystretch}{1.15}
\begin{tabular*}{\textwidth}{@{\extracolsep{\fill}}lllccccccc@{}}
\toprule
Stage & Parameter & Candidate values & Samples/level & Spearman & PRCC & PRCC $95\%$ CI & $\eta^2$ & $S_i$ & Cost ($\times$) \\
\midrule
\multicolumn{10}{@{}l}{\textbf{Si}\quad $N=150$; FC2/FC3 sets: $12/15$; max. $|b_{ij}|/\bar\kappa_{xx}$: $0.94\%$} \\
FC2 & tr2\_ph & $10^{-12}$--$10^{-15}$ & 38/38/37/37 & $+0.066$ & $+0.166$ & $[-0.01,+0.32]$ & $0.034$ & $0.006$ & 1.11 \\
FC2 & nq & $4^3$--$6^3$ & 50 & $+0.076$ & $+0.204$ & $[+0.05,+0.35]$ & $0.010$ & $0.021$ & 1.66 \\
FC2 & zasr & crystal (fixed) & 150 & -- & -- & -- & -- & -- & -- \\
FC3 & supercell & $3^3,4^3$ & 60/90 & $+0.012$ & $+0.483$ & $[+0.35,+0.59]$ & $0.000$ & $0.000$ & $2.37^{\dagger}$ \\
FC3 & cutoff (shell) & $2,3,4$ & 60/60/30 & $-0.604$ & $-0.864$ & $[-0.90,-0.81]$ & $0.372$ & $0.410$ & $1.27^{\dagger}$ \\
FC3 & displacement (\AA) & $0.01,0.02,0.03$ & 50 & $+0.006$ & $+0.015$ & $[-0.15,+0.18]$ & $0.000$ & $0.000$ & $1.00^{\dagger}$ \\
BTE & ngrid & $12^3$--$28^3$ ($\Delta n=4$) & 30 & $+0.595$ & $+0.848$ & $[+0.79,+0.89]$ & $0.364$ & $0.341$ & 1.70 \\
BTE & scalebroad & $0.1,0.5,1,1.5,2$ & 30 & $-0.301$ & $-0.631$ & $[-0.72,-0.50]$ & $0.110$ & $0.108$ & 1.37 \\
\midrule
\multicolumn{10}{@{}l}{\textbf{GaN}\quad $N=150$; FC2/FC3 sets: $24/48$; max. $|b_{ij}|/\bar\kappa_{xx}$: $0.69\%$} \\
FC2 & tr2\_ph & $10^{-13}$--$10^{-16}$ & 37/38/37/38 & $+0.614$ & $+0.787$ & $[+0.71,+0.85]$ & $0.238$ & $0.264$ & 1.11 \\
FC2 & nq & $5^3$--$7^3$ & 50 & $-0.101$ & $-0.222$ & $[-0.35,-0.07]$ & $0.008$ & $0.005$ & 1.57 \\
FC2 & zasr & no, crystal & 75 & $-0.062$ & $-0.146$ & $[-0.29,+0.03]$ & $0.001$ & $0.000$ & 1.00 \\
FC3 & supercell & $4^3,5^3$ & 75 & $-0.025$ & $-0.043$ & $[-0.22,+0.13]$ & $0.000$ & $0.000$ & $1.95^{\dagger}$ \\
FC3 & cutoff (shell) & $2$--$9$ & 18/19/19/19/19/19/19/18 & $-0.573$ & $-0.765$ & $[-0.83,-0.68]$ & $0.676$ & $0.686$ & $1.30^{\dagger}$ \\
FC3 & displacement (\AA) & $0.01,0.02,0.03$ & 50 & $-0.027$ & $-0.021$ & $[-0.17,+0.12]$ & $0.002$ & $0.000$ & $1.00^{\dagger}$ \\
BTE & ngrid & $12^3$--$28^3$ ($\Delta n=4$) & 30 & $+0.203$ & $+0.388$ & $[+0.22,+0.53]$ & $0.073$ & $0.033$ & 2.72 \\
BTE & scalebroad & $0.1,0.5,1,1.5,2$ & 30 & $-0.054$ & $-0.120$ & $[-0.28,+0.04]$ & $0.011$ & $0.004$ & 1.35 \\
\midrule
\multicolumn{10}{@{}l}{\textbf{$\theta$-TaN}\quad $N=160$; FC2/FC3 sets: $12/60$; max. $|b_{ij}|/\bar\kappa_{xx}$: $0.91\%$} \\
FC2 & tr2\_ph & $10^{-12}$--$10^{-15}$ & 40 & $+0.332$ & $+0.537$ & $[+0.38,+0.66]$ & $0.144$ & $0.159$ & 1.06 \\
FC2 & nq & $6^3$--$8^3$ & 54/53/53 & $+0.110$ & $+0.205$ & $[+0.03,+0.35]$ & $0.044$ & $0.005$ & 1.53 \\
FC2 & zasr & crystal (fixed) & 160 & -- & -- & -- & -- & -- & -- \\
FC3 & supercell & $4^3$--$6^3$ & 48/56/56 & $+0.018$ & $+0.119$ & $[-0.05,+0.27]$ & $0.000$ & $0.001$ & $1.84^{\dagger}$ \\
FC3 & cutoff (shell) & $3$--$9$ & 24/24/24/24/24/24/16 & $-0.450$ & $-0.656$ & $[-0.75,-0.53]$ & $0.462$ & $0.410$ & $1.23^{\dagger}$ \\
FC3 & displacement (\AA) & $0.01,0.02,0.03$ & 53/53/54 & $-0.020$ & $-0.021$ & $[-0.16,+0.14]$ & $0.001$ & $0.000$ & $1.00^{\dagger}$ \\
BTE & ngrid & $12^3$--$28^3$ ($\Delta n=4$) & 32 & $+0.360$ & $+0.567$ & $[+0.44,+0.67]$ & $0.131$ & $0.116$ & 2.20 \\
BTE & scalebroad & $0.5,1,1.5,2$ & 40 & $-0.521$ & $-0.709$ & $[-0.77,-0.62]$ & $0.256$ & $0.248$ & 1.63 \\
\bottomrule
\end{tabular*}
\end{table*}

\subsection{\label{sec:numeric-uq}Uncertainty quantification}
Table~\ref{tab:sampling-results} summarizes the sensitivity statistics for the 300~K in-plane conductivity $\kappa_{xx}$ across seven varying numerical parameters for Si and $\theta$-TaN, plus the categorical parameter zasr for GaN.
The one-way variance ratios $\eta^2$ identify distinct dominant parameters for each material: Si is governed by the third-order cutoff, transport mesh, and broadening (all other $\eta^2<0.04$), whereas GaN is dominated by the cutoff and the DFPT threshold ($\eta^2=0.676$ and $0.238$, all other $\eta^2\le0.073$).
In $\theta$-TaN, cutoff, broadening, the DFPT threshold, and the transport mesh all exceed $\eta^2=0.1$ (all other $\eta^2\le0.044$), indicating comparable contributions from force constants and transport integration.
Although $\theta$-TaN responds strongly to nq in the broader univariate scan, restricting joint sampling to $6^3$--$8^3$ limits its baseline $\kappa_{xx}$ variation to $2.9\%$, consistent with its small $\eta^2$ and $S_i$ relative to those of the dominant factors.

Spearman rank correlations and PRCCs show consistent negative associations with the cutoff in all three materials, with $95\%$ confidence intervals excluding zero.
Extending the interaction cutoff to include more real-space anharmonic interactions therefore generally lowers $\kappa_{xx}$ through stronger three-phonon scattering and shorter transport-weighted effective phonon lifetimes.
Because three-phonon scattering matrix elements involve superposition of real-space contributions, locally nonmonotonic responses can still occur, but the overall dependence on the cutoff is substantial.

Rank-based and variance-based measures capture different aspects of the response: a small but monotonic conditional response can yield a high PRCC and a low $\eta^2$, as for the GaN transport mesh (PRCC $+0.388$, $\eta^2=0.073$).
For Si, the supercell PRCC is $+0.483$ while $\eta^2$ is nearly zero.
This arises from the supercell-cutoff constraint, which changes the cutoff distribution between the $3^3$ and $4^3$ cells and masks the size effect in the marginal means.
For $\theta$-TaN, the combination of the $4^3$ supercell and the ninth-shell cutoff is likewise excluded, yielding a supercell PRCC of $+0.119$ but $\eta^2<0.001$.
GaN is not subject to this constraint, and its PRCC and $\eta^2$ are both small, consistent with the weak size dependence found in the univariate scans.

Gaussian-process surrogates trained on the joint samples accurately capture the response of $\kappa_{xx}$ for all three materials, with 5-fold cross-validation $Q^2$ values of $0.966$, $0.988$, and $0.978$ and RMSEs of $1.44$, $2.87$, and $35.72$~W/mK for Si, GaN, and $\theta$-TaN, respectively.
These RMSEs are smaller than the parameter-induced spreads, supporting the use of the surrogate for the distribution analysis.

\begin{figure*}[t]
\centering
\includegraphics[width=\textwidth]{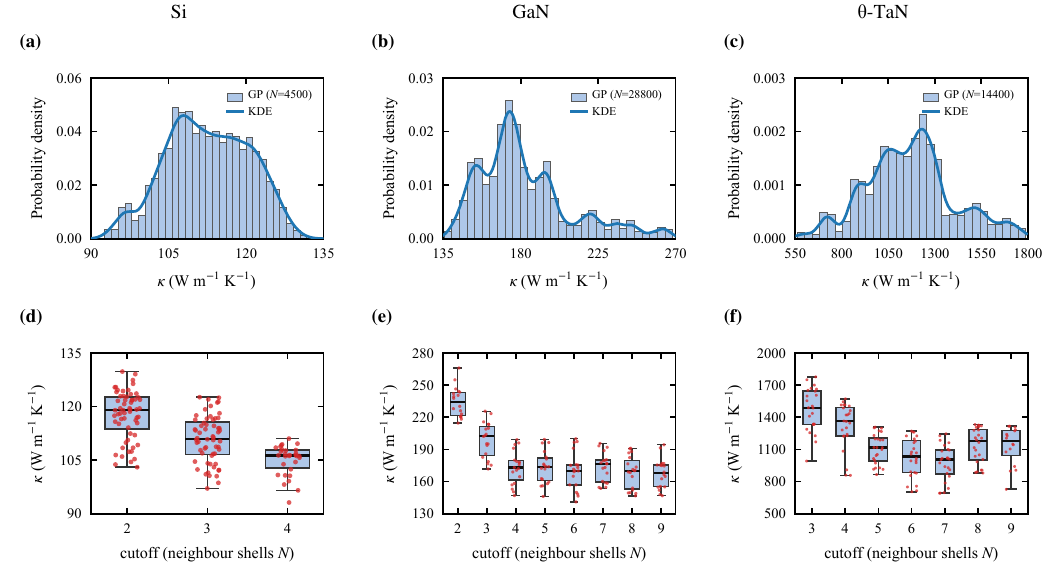}
\caption{In-plane conductivity distributions under joint parameter variation.
Columns correspond to Si, GaN, and $\theta$-TaN.
(a--c) Surrogate-predicted distributions with overlaid kernel density curves.
(d--f) Joint samples grouped by third-order neighbor-shell cutoff. Boxes and central lines denote interquartile ranges and medians.}
\label{fig:numeric-uq}\label{fig:uq-gp}\label{fig:uq-univar}\label{fig:uq-gp-gan}
\end{figure*}

In Figs.~\ref{fig:numeric-uq}(a--c), the surrogate distributions have means of $112.54$, $182.12$, and $1166.4$~W/mK and standard deviations of $7.99$, $26.91$, and $236.1$~W/mK for Si, GaN, and $\theta$-TaN, respectively, giving coefficients of variation of $7.1\%$, $14.8\%$, and $20.2\%$.
Si has a compact distribution, $\theta$-TaN the broadest, and GaN an intermediate width with a high-conductivity tail. For the raw joint samples, the $5$--$95\%$ intervals are $100.6$--$124.5$, $148.6$--$238.6$, and $756.7$--$1598.5$~W/mK, and the skewness is $0.03$, $0.93$, and $0.20$, respectively. Numerical parameter selection alone thus gives spreads of $7.1\%$--$20.2\%$ with the physical model fixed.
We next use surrogate conditional-variance indicators and cutoff-grouped distributions to corroborate the sample-based statistics and clarify how individual parameters shape these distributions.

For Si, the surrogate indicators confirm the dominant factors identified from the direct sample statistics.
In Fig.~\ref{fig:numeric-uq}(d), increasing cutoff from the second to the fourth shell lowers the median from $119.0$ to $106.2$~W/mK, although the cutoff-group distributions overlap substantially.
Because cutoff and transport settings both shape the distribution width, substantial spread remains even when the cutoff is fixed.
Isolating the remaining force-constant effects therefore requires common transport settings for all samples.

For GaN, cutoff and the DFPT threshold also dominate the surrogate indicators ($S_i=0.686$ and $0.264$, respectively), with ARD length scales of $0.28$ and $0.69$ consistent with this dominance.
The zasr, supercell, and displacement indicators are negligible.
In Fig.~\ref{fig:numeric-uq}(e), the median $\kappa_{xx}$ falls from $234.0$ to $173.1$~W/mK between the second and fourth shells and then decreases more gradually, so the high-conductivity tail is mainly associated with short cutoffs.
Because the DFPT threshold changes phonon frequencies and eigenvectors, it alters both phonon group velocities and the three-phonon scattering phase space.
In GaN, the low-frequency acoustic branches show the largest frequency shifts. Relative to $10^{-17}$, the rms frequency deviation below 6~THz falls from $0.39$~THz at $10^{-13}$ to $0.08$~THz at $10^{-16}$, while modes above 14~THz shift by less than $0.02$~THz. The Born effective charges, dielectric tensor, and LO-TO splitting vary by less than $0.2\%$ over $10^{-12}$--$10^{-17}$. The threshold sensitivity of $\kappa_{xx}$ therefore comes from these soft acoustic branches.
Overall, the GaN uncertainty is controlled primarily by the anharmonic cutoff and the DFPT convergence threshold.

For $\theta$-TaN, the coarse threshold $10^{-12}$ raises the raw $\Gamma$-point acoustic frequencies (0.64--0.72~THz) while leaving the optical branches nearly unchanged.
Because the intrinsic three-phonon rates are small, with a median baseline rate about one-fifth that of GaN, this coarse threshold gives $\kappa_{xx}=1041.9$~W/mK, 17\% below the 1256.4~W/mK baseline.
Cutoff and broadening also dominate the surrogate indicators ($S_i=0.410$ and $0.248$, respectively).
In Fig.~\ref{fig:numeric-uq}(f), the group medians of $\kappa_{xx}$ decrease from $1488.0$ at the third shell to $1007.2$ at the seventh shell and then recover to approximately $1177$~W/mK, while substantial spread remains within each group.
The pairwise interaction indicator $S_{ij}$ for mesh and broadening is $0.047$, higher than $0.027$ for Si.
Because cutoff and broadening together determine the distribution width, convergence studies should vary them jointly rather than tuning either separately.

To connect this multivariate uncertainty to the underlying phonon modes, we resolve the conductivity and its variance by frequency. Modes below $8.5$~THz carry $91\%$, $98\%$, and $98\%$ of the conductivity for Si, GaN, and $\theta$-TaN, and $90\%$ of its variance lies below $6.0$, $5.9$, and $6.3$~THz. In $\theta$-TaN, a wide acoustic-optical gap separates the heat-carrying acoustic branches from the optical ones, which contribute little to either $\kappa_{xx}$ or its variance, reflecting the suppressed acoustic-optical three-phonon scattering. For cubic Si, 90\% of the cumulative conductivity is reached at a mean free path of $2.96~\mu$m, whereas the variance of $\kappa^{\mathrm{cum}}(\Lambda)$ reaches 90\% of $\mathrm{Var}[\kappa]$ only at $13.8~\mu$m.

The Cost column of Table~\ref{tab:sampling-results} compares relative first-principles computational costs: FC3 uses estimated DFT costs assuming that the time per configuration scales with atom count, while FC2 and BTE use measured times.
Supercell enlargement and transport-mesh refinement carry the steepest incremental costs ($1.7$--$2.7\times$ per step), whereas tightening \texttt{tr2\_ph} and adding cutoff shells cost much less ($\le 1.3\times$).
Balancing sensitivity against cost therefore favors checking \texttt{tr2\_ph} and stepping through cutoff shells first, keeping the supercell near the supercell-cutoff limit, and refining the transport mesh only when transport sensitivity warrants it.

\subsection{\label{sec:reference-correction}Mesh and broadening correction}
The raw joint distributions combine contributions from force-constant construction and BTE transport settings, so the observed spread cannot be attributed to either stage alone.
Mapping all samples to a common reference via Eq.~\eqref{eq:correction} can separate these contributions only if the baseline-calibrated transport correction remains transferable to the sampled FC2/FC3 settings.
We test this assumption with the $2^3$ full-factorial cross-stage results (Sec.~\ref{sec:sampling-results} and SM Sec.~IV) and then apply the calibrated correction to quantify the residual force-constant uncertainty and the error of the correction itself.
The magnitudes of the normalized cutoff main effects are $6.83\%$, $14.89\%$, and $10.32\%$ for Si, GaN, and $\theta$-TaN, respectively, whereas pairwise interactions remain below $1\%$.
When the eight factorial results are fitted in log space using only main effects, the maximum relative residuals are $0.93\%$, $0.67\%$, and $0.49\%$ for Si, GaN, and $\theta$-TaN, respectively.
These residuals indicate approximate separability of the relative transport correction from the force-constant construction over the tested factorial levels.

\begin{figure*}[t]
\centering
\includegraphics[width=\textwidth]{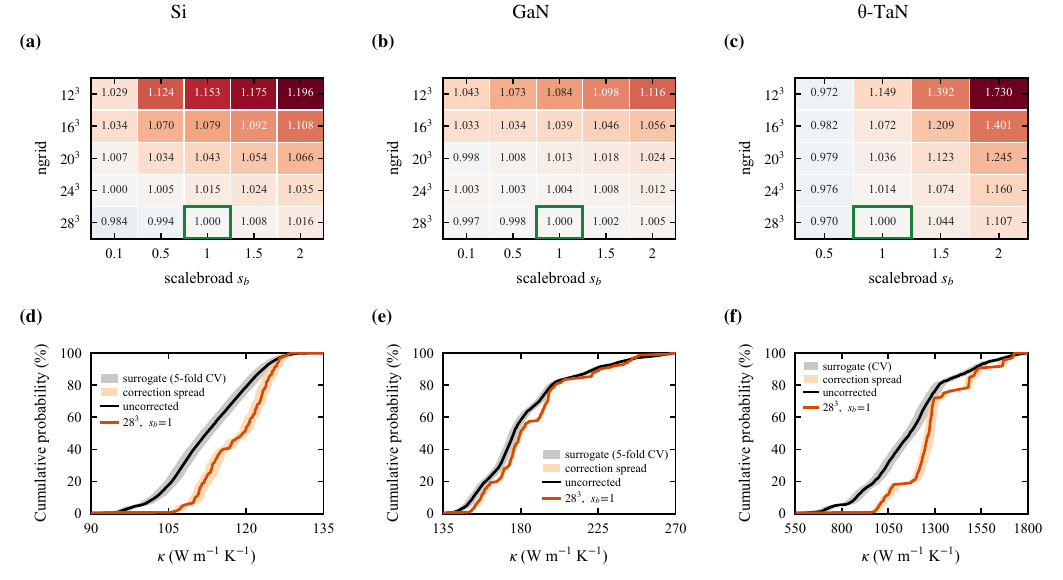}
\caption{Mesh and broadening correction and resulting conductivity distributions.
Columns correspond to Si, GaN, and $\theta$-TaN.
(a--c) Correction factors $C(n,s_b)$ as functions of transport mesh and broadening. Green frames mark the reference settings $(28^3,s_b=1.0)$.
(d--f) Uncorrected surrogate distributions over the full domain (black curves) and joint-sample distributions after correction to the common reference (orange curves).
Gray bands show surrogate predictions shifted by $\pm$ the 5-fold cross-validation RMSE. Orange bands show the envelope of the relative and absolute correction schemes widened by cross-stage interaction errors.}
\label{fig:correction}
\end{figure*}

Figures~\ref{fig:correction}(a--c) show how the correction factors $C(n,s_b)$ depend on mesh and broadening.
Coarse meshes combined with large broadening strongly suppress conductivity ($C>1$).
For Si and GaN, refining the mesh from $12^3$ to $28^3$ narrows $C$ from $1.029$--$1.196$ and $1.043$--$1.116$ to $0.984$--$1.016$ and $0.997$--$1.005$, respectively, showing that finer meshes resolve energy conservation better and reduce sensitivity to broadening.
In contrast, the $\theta$-TaN factors span $0.970$--$1.730$ overall and remain $0.970$--$1.107$ at $28^3$, indicating persistent broadening dependence.
Mesh and broadening therefore cannot be converged independently and must be calibrated jointly.

Figures~\ref{fig:correction}(d--f) compare the uncorrected surrogate cumulative distributions over the full domain (black curves) with the joint samples mapped to $(28^3,s_b=1.0)$ via Eq.~\eqref{eq:correction} (orange curves).
For the joint samples, correction increases the mean $\kappa_{xx}$ of all three materials, but its effect on distribution width differs.
For Si, the mean shifts from $112.38$ to $118.12$~W/mK and $\sigma_\kappa$ drops by $24\%$ ($7.84$ to $5.98$~W/mK).
Thus, the sampled transport settings lower the conductivity and widen the distribution relative to the common reference.
After correction, the cutoff $\eta^2$ rises from $0.372$ to $0.773$, while mesh and broadening fall from $0.364$ and $0.110$ to $0.050$ and $0.018$, so the residual spread is concentrated in the third-order interaction range.
For GaN, the mean rises from $182.05$ to $187.06$~W/mK while $\sigma_\kappa$ barely changes ($26.16$ to $26.27$~W/mK, $+0.9\%$ in variance).
The cutoff and DFPT threshold $\eta^2$ values remain high at $0.706$ and $0.253$ (from $0.676$ and $0.238$), indicating that transport settings mainly shift the distribution center while force-constant parameters control its width.
For $\theta$-TaN, the mean rises from $1166.7$ to $1290.3$~W/mK and $\sigma_\kappa$ falls by $22\%$ ($240.9$ to $188.5$~W/mK). The variance drops by $38.7\%$, which matches the $38.7\%$ sum of the raw mesh and broadening $\eta^2$ values ($0.131+0.256$).
Mesh and broadening $\eta^2$ values decrease from $0.131$ and $0.256$ to $0.013$ and below $0.001$, whereas cutoff and DFPT threshold $\eta^2$ values rise from $0.462$ and $0.144$ to $0.701$ and $0.318$.
Transport integration therefore accounts for a substantial part of the raw spread, while the residual uncertainty after correction is dominated by force-constant parameters. After correction, GaN and $\theta$-TaN have nearly equal force-constant coefficients of variation of $14.0\%$ and $14.6\%$, about three times the $5.1\%$ of Si.
Taken together, these results show a material-dependent shift in the controlling stage: Si becomes cutoff-dominated, whereas GaN and $\theta$-TaN retain appreciable contributions from both the cutoff and the DFPT threshold.
Convergence should accordingly prioritize the anharmonic cutoff in Si and, in GaN and $\theta$-TaN, both the cutoff and the DFPT threshold.
Because transport integration substantially broadens the raw $\theta$-TaN distribution, mesh-broadening calibration is also required.

The common reference itself is not fully converged, so the corrected conductivities retain a systematic bias relative to fully converged transport integration.
Extrapolation to an infinite mesh would require an asymptotic fit such as $\kappa(n)=\kappa_{\infty}-a n^{-p}$, but the finite mesh sequence ($12^3$--$28^3$) provides limited constraints on both $\kappa_{\infty}$ and $p$, so such an extrapolation could introduce substantial fitting and extrapolation errors.
We therefore use the largest-mesh calibration point, $28^3$ with $s_b=1.0$, as the reference, and the resulting finite-transport bias is retained in the corrected conductivities but excluded from the error bands.

Two distinct approximation errors remain: the surrogate reconstruction error and the error in the mesh and broadening correction.
Shifting the surrogate predictions by $\pm$ the 5-fold cross-validation RMSEs reported in Sec.~\ref{sec:numeric-uq} defines the gray bands in Figs.~\ref{fig:correction}(d--f), indicating the scale of the surrogate reconstruction uncertainty.
The correction error, in turn, has two contributions.
First, multiplicative (relative) and additive (absolute) corrections give different corrected values, and taking their range with the same broadening correction defines the scheme envelope.
Second, residual interactions between force-constant and transport settings make the transfer only approximate.
Cross-stage interaction errors, estimated as $\sigma_\kappa\sqrt{\sum_{\mathrm{cross}}S_{ij}}$ with $\sigma_\kappa$ the raw joint-sample standard deviation and $S_{ij}$ the surrogate pairwise indices summed over pairs containing one force-constant factor and one transport factor, are $\pm1.14$, $\pm1.28$, and $\pm21.35$~W/mK for Si, GaN, and $\theta$-TaN, respectively.
Adding these errors to the scheme envelope gives sample-wise lower and upper bounds, corresponding to relative deviations from the corrected central values of $-2.9\%$ to $+2.7\%$ for Si, $-2.2\%$ to $+3.0\%$ for GaN, and $-6.0\%$ to $+9.6\%$ for $\theta$-TaN; the quantiles of these bounds define the orange bands in Figs.~\ref{fig:correction}(d--f).
The larger scheme dependence and interaction error for $\theta$-TaN produce a wider envelope.
The gray and orange bands thus quantify the surrogate and correction errors, while the horizontal extent reflects the parameter-induced spread.

\section{\label{sec:discussion}Discussion}
Because the dominant numerical factors and corrected distributions differ among Si, GaN, and $\theta$-TaN, numerical settings must be assessed on a material-specific basis.
By combining univariate scans with global uncertainty quantification, the hybrid workflow provides convergence priorities and quantifies uncertainty within an explicit parameter domain for pure-DFT calculations.

Beyond the DFPT-MLIP-BTE route used here, the workflow accommodates finite-difference extraction of both second- and third-order force constants, as validated in Sec.~\ref{sec:validation}.
Switching the FC2 module and adjusting its sampling factors therefore extends joint sampling and surrogate analysis to the finite-difference MLIP-BTE route.
Because the force-constant modules are interchangeable, different solvers can likewise be analyzed within the same framework.

Such modularity does not, however, remove a central constraint on constructing FC3 with MACE: its local radial cutoff limits the interaction range, and the small radial envelope near $5.8$--$6.0$~\AA{} ($r_{\max}=6$~\AA{} per message-passing layer) may leave higher derivatives poorly constrained, increasing errors in the extracted third-order force constants.
In Si, fine-tuned MACE reproduces the DFT cutoff response within the adopted range but diverges near this edge (SM Sec.~X).
We therefore cap the cutoff at $5.8$~\AA{}, covering the short-range third-order interactions commonly used for heat transport~\cite{esfarjani2011heat,lindsay2012thermal,kundu2021tan}.
Two message-passing layers yield a finite $12$~\AA{} receptive field via two-hop couplings, beyond which interactions are absent by construction.
How to include such long-range interactions in MLIPs remains an open question~\cite{creedSixOpenQuestions2026}, and their effect on anharmonic transport is unresolved.
Within this bound, $\kappa_{xx}$ plateaus beyond the fourth shell in GaN, continues to decrease through the fourth shell in Si, and still fluctuates at outer shells in $\theta$-TaN, so couplings beyond $5.8$~\AA{} cannot be ruled out a priori.
Applying this cutoff-resolved UQ workflow to potentials with larger radial cutoffs or explicit long-range terms, validated against targeted large-supercell DFT, could offer a systematic way to separate numerical scatter from long-range anharmonic contributions.

The XC functional also introduces uncertainty in the absolute conductivity.
For $\theta$-TaN, the lower conductivity obtained here partly reflects our PBE reference relative to the LDA reference used by Kundu et al.~\cite{kundu2021tan}.
Under identical parameter and scattering settings, LDA increases the in-plane conductivity by $20.7\%$, bringing it close to the value reported in that work.
This increase mainly reflects the smaller primitive-cell volume and higher group velocities of heat-carrying phonons.
Because the functional is fixed in our sampling, this difference is not included in the numerical uncertainty distributions above.

More generally, prediction reliability depends on both model and numerical uncertainty.
With the potential and scattering mechanisms fixed, our study quantifies numerical uncertainty in force-constant construction and phonon transport.
Other numerical settings, including planewave cutoffs, electronic $k$ meshes, and self-consistency thresholds, are held fixed and not included as sampling variables.
Coherent phonon contributions, evaluated separately, are small for all three materials and are neglected (SM Sec.~XV).
The transport calculations also use a single BTE implementation.
Benchmarks of different BTE solvers agree to about $1\%$ for identical force constants~\cite{srivastava2025computational}, and a $1\%$ inter-solver difference changes the coefficients of variation by at most about $0.1$ percentage point.
The raw numerical spreads ($7.1\%$--$20.2\%$) are comparable to or larger than the MLIP substitution errors (at most $6.6\%$).
Convergence settings therefore carry as much weight as the potential or the functional in comparisons across studies.
Model uncertainties associated with XC functionals, pseudopotentials, MLIPs, and scattering mechanisms, including the omitted electron-phonon channel in $\theta$-TaN, are not included in the current distributions.
A more complete assessment of prediction reliability would also account for these model-level uncertainties.

\section{\label{sec:concl}Conclusions}
This work extends convergence testing of first-principles lattice thermal conductivity from univariate scans to multivariate numerical UQ over a constrained parameter space.
Propagating joint variations across harmonic, anharmonic, and transport settings with the physical model fixed yields 300~K in-plane conductivity distributions with coefficients of variation of $7.1\%$ for Si, $14.8\%$ for GaN, and $20.2\%$ for $\theta$-TaN, including a pronounced high-conductivity tail for GaN.
The third-order interaction cutoff is a major source of numerical uncertainty in all three materials.
Beyond the cutoff, conditional-variance indicators show material-dependent sensitivities to the transport mesh, broadening, and the DFPT linear-response threshold.
They also indicate nonadditive coupling between mesh and broadening in Si and $\theta$-TaN.
Mapping the joint samples to common transport settings reduces the standard deviation by about $24\%$ for Si and $22\%$ for $\theta$-TaN, with little change for GaN, separating transport-integration spread from force-constant uncertainty.
Cross-validation RMSEs quantify the surrogate reconstruction error, while correction envelopes widened by surrogate cross-stage interactions keep the sample-wise transfer error within $-2.9\%$ to $+2.7\%$ for Si, $-2.2\%$ to $+3.0\%$ for GaN, and $-6.0\%$ to $+9.6\%$ for $\theta$-TaN of the corrected central values.
Together, these results provide an uncertainty budget rather than a single sensitivity ordering.

The DFPT-MLIP-BTE workflow replaces DFT force evaluations for displaced configurations with a fine-tuned MACE potential, while stratified joint sampling with force-constant reuse makes multivariate UQ affordable.
Gaussian-process surrogates extend the finite calculations across the feasible candidate domain, so that the resulting distributions, variance indicators, and cost estimates can guide parameter selection and convergence planning for pure-DFT calculations.
Because the force-constant modules are interchangeable, the same procedure can be extended to other materials, finite-difference force-constant routes, and different BTE solvers.
Extending the framework to additional scattering channels such as four-phonon or electron-phonon coupling would further broaden its use.

\begin{acknowledgments}
This work was supported by the National Natural Science Foundation of China (Grant No.~52306081) and the Fundamental Research Funds for the Central Universities (Grant No.~531118010723).
We thank the National Supercomputing Center in Changsha for providing computational resources.
\end{acknowledgments}

\makeatletter
\immediate\write\@auxout{\string\citation{apsrev42Control}}
\makeatother
\bibliographystyle{apsrev4-2}
\bibliography{apssamp}
\end{document}